\documentclass[prc,aps,nofootinbib,twocolumn,superscriptaddress]{revtex4-2} 

\usepackage{graphicx}
\usepackage{color}
\usepackage{enumerate}
\usepackage{amssymb}
\usepackage{amsmath}
\usepackage{amsfonts}
\usepackage{bbm}
\usepackage{dsfont}
\usepackage{url}
\usepackage{CJK}
\usepackage[normalem]{ulem}
\usepackage[colorlinks=true,allcolors=blue,breaklinks]{hyperref}

\renewcommand{\vec}[1]{\mbox{\boldmath $#1$}}

\begin{document}
\begin{CJK*}{UTF8}{}

\title{
Time-dependent approach to reaction theory for complex quantum systems}

\author{Kazuki Yoshida (\CJKfamily{min}{吉田司輝})}
\affiliation{ 
Department of Physics, Kyoto University, Kyoto 606-8502,  Japan} 

\author{Kouichi Hagino (\CJKfamily{min}{萩野浩一})}
\affiliation{ 
Department of Physics, Kyoto University, Kyoto 606-8502,  Japan} 
\affiliation{Institute for Liberal Arts and Sciences, Kyoto University, Kyoto 606-8501, Japan}
\affiliation{ 
RIKEN Nishina Center for Accelerator-based Science, RIKEN, Wako 351-0198, Japan
}

\author{Kotaro Uzawa (\CJKfamily{min}{鵜沢浩太朗})}
\affiliation{ 
Nuclear Data Center, Japan Atomic Energy Agency, Tokai 319-1195,  Japan} 

\begin{abstract}
We investigate the time-dependent version of the non-equilibrium Green function method 
for transmission coefficients in complex systems. 
According to the Plancherel theorem, 
the time average of transmission coefficients coincides 
with the energy average of transmission coefficients. Using simple schematic models with random matrices, we numerically demonstrate this correspondence. We find that the time evolution 
can be terminated at a relatively early time to obtain the asymptotic value of the time average. 
This suggests a significant numerical advantage of the time-dependent approach over the time-independent 
approach with the non-equilibrium Green function, which would require an inversion of a large 
matrix at each value of energy. Moreover, we point out that the time-dependent approach provides an intuitive 
view of the non-equilibrium dynamics, as a time evolution of a distribution function.  
\end{abstract}

\maketitle
\end{CJK*}

\section{Introduction}

Understanding reaction and transport phenomena in complex quantum systems is a fundamental problem in many branches of physics \cite{Fyodorov2005}. Such systems are often characterized by a large number of internal degrees of freedom and are coupled to external environments through which particles enter or leave the systems. A theoretical description of these processes thus requires a framework which treats both the internal dynamics and the coupling to external channels. The non-equilibrium Green function (NEGF) method provides a powerful framework for this purpose\cite{Datta1995,Datta2005}. One of the attractive features of the method is that the effects of the coupling to external environments can be incorporated into an effective Hamiltonian of the system through self-energies. This allows one to describe reaction and transport phenomena in terms of the intrinsic degrees of freedom of the system without explicitly treating the dynamics in the external environments. 

The NEGF method has been extensively 
employed to describe electron transport 
in mesoscopic systems \cite{Datta1995,Datta2005,Nardelli1999,Damle2001,Taylor2001,Alhassid2000}. 
It has recently been applied also to nuclear fission \cite{Bertsch2020,Bertsch2022,Bertsch2023,Uzawa2023,Uzawa2024,Uzawa2025}. 
In these applications, 
one considers a transmission coefficient between two reservoirs through intermediate bridge 
states. In the case of electron transport, the reservoirs correspond to the lead electrodes while the bridge system 
corresponds to nanodevices such as molecules or quantum dots. 
On the other hand, for the fission problem, 
one considers an effective Hamiltonian for a fissioning nucleus, and considers a shape transition from 
a configuration in a compound nucleus to fission doorway states, 
through nuclear configurations around a saddle point of a fission barrier. 
Despite the considerable differences in the physical nature and energy scales of these problems, the underlying theoretical framework is essentially the same. 

In both cases, the transmission coefficient is computed using a simple trace formula involving the Green function of the system as well as the coupling matrices associated with the external channels. For complex quantum systems with a high density of intrinsic states, the transmission coefficients often exhibit rapid fluctuations as a function of energy, reflecting the underlying resonance structure. In many practical applications, however, one is not interested in the detailed energy dependence of the transmission coefficients but rather in their average properties. Moreover, the fine structure of the transmission coefficients may not be resolved experimentally because of the finite energy resolution. 
Although the trace formula itself is simple, its numerical implementation may be computationally demanding for systems with a large number of internal degrees of freedom. In particular, a direct evaluation of the energy average of a transmission coefficient requires an inversion of a large matrix at many values of energy. It is therefore highly desirable to develop an alternative approach which allows one to evaluate such average quantities without explicitly resolving the detailed resonance structure of the transmission coefficients.

A promising way to achieve this is to reformulate the NEGF method in the time domain.
Very recently, in Ref. \cite{Lacroix2026}, 
Lacroix et al. employed the time-dependent wave packet approach and discussed a relation to the 
NEGF method. A wave packet is a linear superposition of the energy eigenstates, 
and it was shown that the transmission coefficient in the time-dependent wave packet approach corresponds to 
the energy average with the weight factor corresponding to the energy distribution of the initial wave 
packet. See also Ref. \cite{Tokieda2017}. 

In this paper, we instead utilize 
the Plancherel theorem, which guarantees the equivalence between the energy average and the time average of a transmission coefficient, and discuss the correspondence between the time-independent and the 
time-dependent approaches. 
To this end, we employ schematic models \cite{Bertsch2017,Bertsch2021,Hagino2021,Weidenmuller2022,Weidenmuller2024}
based on the Gaussian Orthogonal Ensemble (GOE) of random matrices. 
Rather than explicitly treating the scattering process as in the time-dependent wave packet approach, we shall 
assume that a single state in a system is populated at the initial time $t=0$, as in 
the treatment of nuclear fission\cite{Bertsch2023,Uzawa2023,Uzawa2024,Uzawa2025}, 
and consider the time evolution from that initial configuration. 

The paper is organized as follows. In Sec. II, we briefly summarize the non-equilibrium Green function method, 
and introduce its time-dependent counterpart. 
In Sec. III, we apply the time-dependent approach to the schematic models and discuss 
the advantages of the time-dependent approach over the time-independent approach. 
In Sec. IV, we discuss the numerical efficiency of the time-dependent approach. 
We then summarize the paper in Sec. V. 

\section{Non-equilibrium Green function method}

\subsection{Time-independent approach}

We first summarize the non-equilibrium Green function method in the energy domain. 
For this purpose, we consider the following effective Hamiltonian for a bridge system, 
\begin{equation}
    \hat{H}_{\rm eff}=H-i\frac{\Gamma}{2}, 
    \label{eq:H}
\end{equation}
where $\Gamma$ is the imaginary part of the self-energy arising from couplings to the reservoirs and 
$H$ is the Hamiltonian of a system including the real part of the self-energy. 
In the discrete-basis formalism \cite{Alhassid2020b,Lacroix2026}, $H$ and $\Gamma$ are represented as $N\times N$ 
matrices, where $N$ is the number of configurations (or sites) of the system. 

We assume that the first site of the system $(i=1)$ is populated 
by a reaction, while there are several decay modes, $k$, of the system. 
The matrix $\Gamma$ is thus given by, 
\begin{equation}
    \Gamma=\sum_k\Gamma_k+\Gamma_{\rm in}, 
\end{equation}
where $\Gamma_{\rm in}$ is due to the coupling of the system to the reaction coordinate. 
The transmission coefficient $T_k(E)$ from the entrance site $i=1$ to the decay 
channel $k$ is then given by \cite{Datta1995,Datta2005}, 
\begin{equation}
T_k(E)={\rm Tr}(\Gamma_{\rm in}G^\dagger(E)\Gamma_kG(E)),
\label{eq:datta}
\end{equation}
where $E$ is the energy of the system and $G$ is the retarded Green function given by 
\begin{equation}
G(E)=\frac{1}{E-\hat{H}_{\rm eff}}.
\label{eq:green}
\end{equation}
See Ref. \cite{Alhassid2021} for a derivation based on the $S$-matrix theory, and the 
Appendix for the connection to the absorption probability in the continuum limit. 

If one takes diagonal decay matrices, $(\Gamma_{\rm in})_{ij}=\gamma_{\rm in}\,\delta_{i,1}\delta_{j,1}$ and 
$(\Gamma_k)_{i,j}=\gamma_i^{(k)}\,\delta_{i,j}$,
the transmission coefficient reads \cite{Bertsch2021}, 
\begin{equation}
    T_k(E)=\gamma_{\rm in}\sum_i\gamma_i^{(k)}|G(E)_{i1}|^2, 
    \label{eq:datta2}
\end{equation}
and thus 
the branching ratio $B=T_k/T_{k'}$ is independent of $\gamma_{\rm in}$.
\footnote{
In Eq.~(\ref{eq:datta2}), in addition to the prefactor, 
$G(E)$ itself also depends on $\gamma_{\rm in}$.
However, this dependence cancels in the branching ratio for a fixed value of $E$, 
because $G_{i1}(E)$ can be expressed as 
$G_{i1}(E)=(G_0(E))_{i1}/(1+\tfrac{i}{2}\gamma_{\rm in}(G_0(E))_{11})$, 
where $G_0(E)=[E-H+i\sum_k\Gamma_k/2]^{-1}$ denote the Green's
function without the entrance width, $\Gamma_{\rm in}$. }

When the width for the entrance channel, $\gamma_{\rm in}$, is set to be zero, the matrix element 
of the Green function, $G(E)_{i1}$, is proportional to the wave function at site $i$, $\psi_i$, 
that is, $\psi_i\propto G(E)_{i1}$ (see Eq. (\ref{eq:wavefunction}) in Appendix). 
Using the wave function thus defined, one can compute the probability current $J$ from the site $i$ to another 
site $j$ as \cite{Alhassid2020b,Silva1992,Boykin2010,Schumacher2016,Mister2021},
\begin{equation}
    J_{i\to j}(E)=\frac{2}{\hbar}\,H_{ij}\,{\rm Im}(\psi_i\psi_j^*), 
\end{equation}
where ${\rm Im}$ denotes the imaginary part. 

\subsection{Time-dependent approach}

Let us next discuss the time-dependent approach. 
To this end, we start with the Plancherel theorem \cite{Arfken2013}, 
which is also often referred to as the Parseval theorem, 
\begin{equation}
\int^\infty_{-\infty}dE\,|\tilde{f}(E)|^2 = 2\pi\int^\infty_{-\infty}dt\,|f(t)|^2, 
\end{equation}
where $\tilde{f}(E)$ is the Fourier transform of $f(t)$, 
\begin{equation}
    \tilde{f}(E)=\int^\infty_{-\infty}dt\,e^{iEt}f(t). 
\end{equation}
Applying this to 
the relation between the Green function (\ref{eq:green}) and its  Fourier transform \cite{Volya2009,Volya2025}
\footnote{
This relation can be proved by noticing, 
%
$e^{i(E-\hat{H}_{\rm eff})t/\hbar}=\frac{\hbar}{i}(E-\hat{H}_{\rm eff})^{-1}\,\frac{d}{dt}e^{i(E-\hat{H}_{\rm eff})t/\hbar}$, 
%
and $e^{i(E-\hat{H}_{\rm eff})t/\hbar}\to 0$ as $t\to\infty$ due to the imaginary part of $\hat{H}_{\rm eff}$. }
, 
\begin{equation}
    G(E)=-\frac{i}{\hbar}\int^\infty_0dt\,e^{i(E-\hat{H}_{\rm eff})t/\hbar}, 
    \label{eq:green-time}
\end{equation}
one immediately obtains (see Eq. (\ref{eq:datta2})), 
\begin{equation}
\int^\infty_{-\infty}dE\,T_k(E)=\frac{2\pi}{\hbar}
    \gamma_{\rm in}
    \int^\infty_0dt\,\sum_{i}\gamma_i^{(k)}|\psi_i(t)|^2,  
    \label{eq:e-average}
\end{equation}
where 
\begin{equation}
    \psi_i(t)=\langle i|e^{-i\hat{H}_{\rm eff}t/\hbar}|1\rangle, 
    \label{eq:tdwf}
\end{equation}
is the $i$-th component of the time-dependent wave function at $t$ with the initial condition of $|\psi(t=0)\rangle=|1\rangle$. 
If one divides the left-hand side of Eq. (\ref{eq:e-average}) by $\Delta E$, i.e., 
the range of energy in which the transmission coefficient has 
a significant value, one obtains the energy average of the transmission coefficient. 

Using the relation
\begin{equation}
    \psi_i\propto G(E)_{i1}=-\frac{i}{\hbar}\int^\infty_0dt\,e^{iEt/\hbar}\psi_i(t), 
\end{equation}
one can derive a similar relation to Eq. (\ref{eq:e-average}) for the probability current. 
The result is, 
\begin{equation}
    \int^\infty_{-\infty}dE\,J_{i\to j}(E)=\frac{2\pi}{\hbar}\int^\infty_0dt\,\tilde{J}_{i\to j}(t), 
    \label{eq:flux}
\end{equation}
where the time-dependent current is defined as, 
\begin{equation}
    \tilde{J}_{i\to j}(t)=\frac{2}{\hbar}\,H_{ij}\,{\rm Im}(\psi_i(t)\psi_j(t)^*).  
\end{equation}

\section{Illustration with schematic models}

\subsection{1GOE model}

\begin{figure}[tb] 
\begin{center} 
\includegraphics[width=0.7\columnwidth]{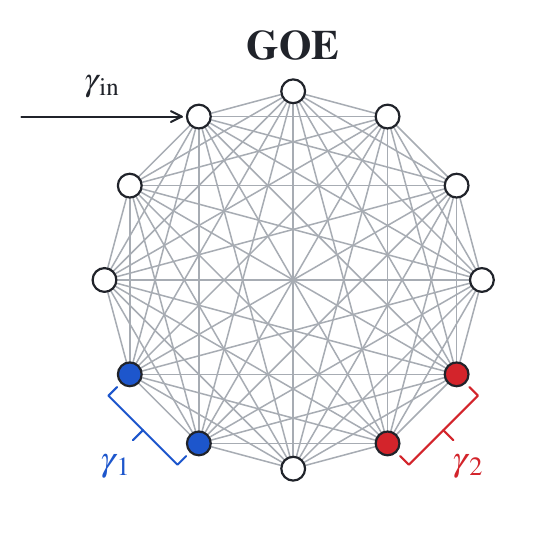} 
\caption{A schematic illustration of model 1. The model is based on the Gaussian Orthogonal Ensemble (GOE) of random matrices. 
The entrance configuration is populated with a reaction and has a decay width $\gamma_{\rm in}$ arising from the coupling 
to the reaction channel. There are two decay channels 1 and 2, with the decay widths of $\gamma_1$ and $\gamma_2$, respectively. 
}
\label{fig:model1}
\end{center} 
\end{figure} 

Let us now numerically demonstrate the equality in Eq. (\ref{eq:e-average}) using schematic models. 
To this end, we first consider a model which consists of a random matrix with the Gaussian Orthogonal 
Ensemble (GOE). 
The model, employed in Ref. \cite{Bertsch2017} to discuss the dynamics of nuclear fission, is schematically 
illustrated in Fig. \ref{fig:model1}. 
The elements of the Hamiltonian $H$ in Eq. (\ref{eq:H}) are generated as, 
\begin{equation}
    H_{ij}=r_{ij}v_{\rm GOE}(1+\delta_{i,j})^{1/2}, 
\end{equation}
where $r_{ij}=r_{ji}$ is a random number from a Gaussian distribution with unit variance, $\langle r_{ij}\rangle=0$ and 
$\langle r^2_{ij}\rangle=1$, and $v_{\rm GOE}$ is the strength of the couplings among the configurations. 
Notice that 
random matrix theory, particularly the GOE, has been widely used to describe the statistical properties of complex nuclear systems and compound-nucleus reactions \cite{Weidenmueller2009,Mitchell2010,Papenbrock2007}, 
and thus this model can be regarded as a compound nucleus model.

For the decay matrices, 
we assume that there are two decay modes, for which $N_1$ sites have a decay width $\gamma_1$ and 
$N_2$ sites have a decay width $\gamma_2$\footnote{Here, $\gamma_k$ is a number, not to be confused with a matrix commonly used in reaction theory.}. Here, we have assumed that 
$\gamma_i^{(k)}$ does not depend on $i$ within each decay channel. 
The decay matrices thus read,
\begin{eqnarray}
     (\Gamma_1)_{i,j}&=&\gamma_1\,\delta_{i,j}~~~(2\leq i,j \leq 1+N_1), \\
    (\Gamma_2)_{i,j}&=&\gamma_2\,\delta_{i,j}~~~(2+N_1 \leq i,j \leq 1+N_1+N_2). 
\end{eqnarray}
With these decay matrices, Eqs. (\ref{eq:datta2}) and (\ref{eq:e-average}) are expressed as, 
\begin{equation}
    T_k(E)=\gamma_{\rm in}\gamma_k\sum_{i\in k}|G(E)_{i1}|^2,
\end{equation}
and 
\begin{equation}
\int^\infty_{-\infty}dE\,T_k(E)=\frac{2\pi}{\hbar}
    \gamma_{\rm in}\gamma_k
    \int^\infty_0dt\,\sum_{i\in k}|\psi_i(t)|^2,  
\end{equation}
respectively. 

\begin{figure}[tb] 
\begin{center} 
\includegraphics[width=1.0\columnwidth]{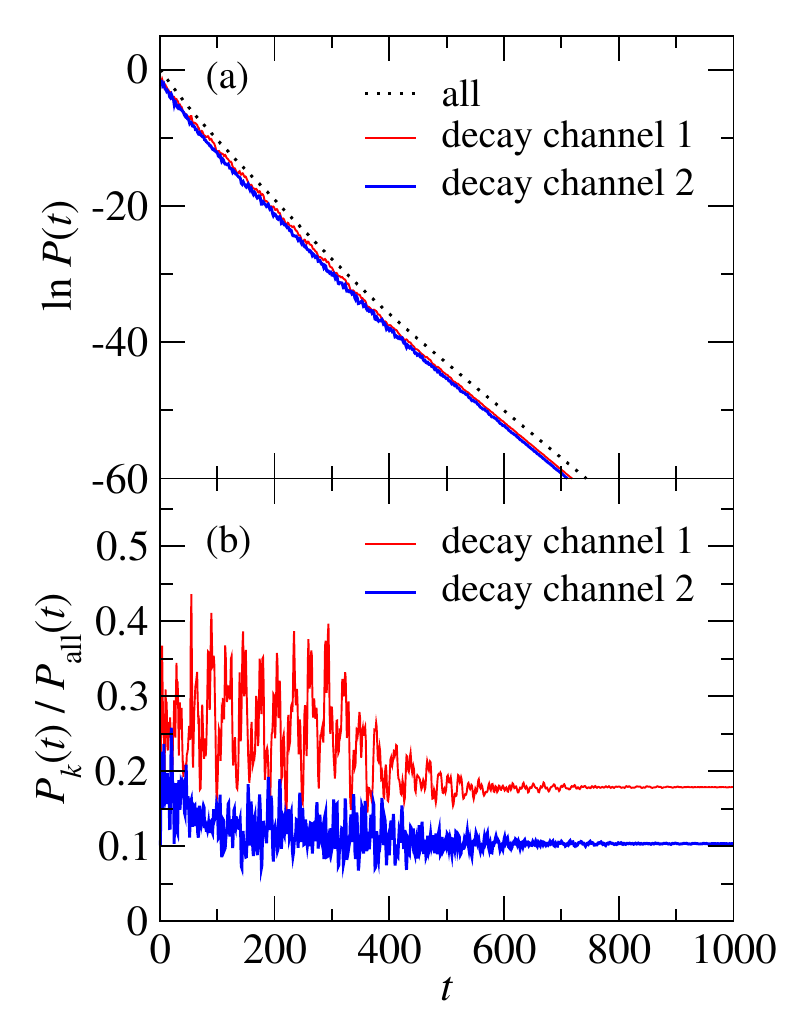} 
\caption{(a) The norm of the wave function, Eq. (\ref{eq:norm}), as a function of time $t$ for the 1-GOE model 
shown in Fig. \ref{fig:model1}. The black thin dotted line shows the norm of the whole wave function, while the red thin solid line and the 
blue thick solid line denote the norm for the decay channels 1 and 2, respectively. 
(b) The ratios of the norm for the decay channels to the norm of the whole wave function. The meaning of each line is the same as 
in the upper panel. 
}
\label{fig:survival}
\end{center} 
\end{figure} 

The upper panel of Fig. \ref{fig:survival} shows the time dependence of the wave function norms, 
\begin{equation}
    P(t)=\sum_i|\psi_i(t)|^2, 
\label{eq:norm}
\end{equation}
where the time-dependent wave function $\psi_i(t)$ is given by Eq. (\ref{eq:tdwf}). 
To this end, we take the coupling strength $v_{\rm GOE}=0.1$ and the dimension $N$=100 for the GOE matrix, with 
$N_1=N_2=25$ for the decay channels. The decay widths are taken as $\gamma_{\rm in}$=0.001, $\gamma_1=0.1$, and $\gamma_2=0.5$. 
Here, we take the natural unit, $\hbar=c=1$. 
In the figure, the black dotted line shows the total norm, while the red thin solid line and the blue thick solid line 
denote the norms for the decay channels 1 and 2, respectively, which are obtained by restricting the sum in Eq. (\ref{eq:norm}) 
only to the configurations in the channels 1 and 2. 
That is, $P_{\rm all}(t)=\sum_{i:all}|\psi_i(t)|^2$ and $P_k(t)=\sum_{i\in k}|\psi_i(t)|^2$.
Because of the imaginary part of the total Hamiltonian, Eq. (\ref{eq:H}), the norm decreases as a function of time. 
Notice that the logarithmic slope of $P(t)$ is not a constant, because all the configurations do not decay in the same manner, 
and thus the decay does not follow a simple exponential law. 
The lower panel of the figure shows the ratios $P_k(t)/P_{\rm all}(t)~~(k=1,2)$, that is, the ratio of the solid lines to the 
dotted line in the upper figure. 
It is interesting to notice that the ratios first oscillate rapidly as a function of $t$, and then become constant values 
at large $t$. 
Notice that $P_k(t)$ itself quickly approaches zero due to the damping 
factor $P_{\rm all}(t)$, and the branching ratio converges to the asymptotic value much more quickly than the ratios 
shown in the lower panel of Fig. \ref{fig:survival} 
(see Fig. \ref{fig:t-dep-tcoefficient} below).

\begin{figure}[tb] 
\begin{center} 
\includegraphics[width=1.0\columnwidth]{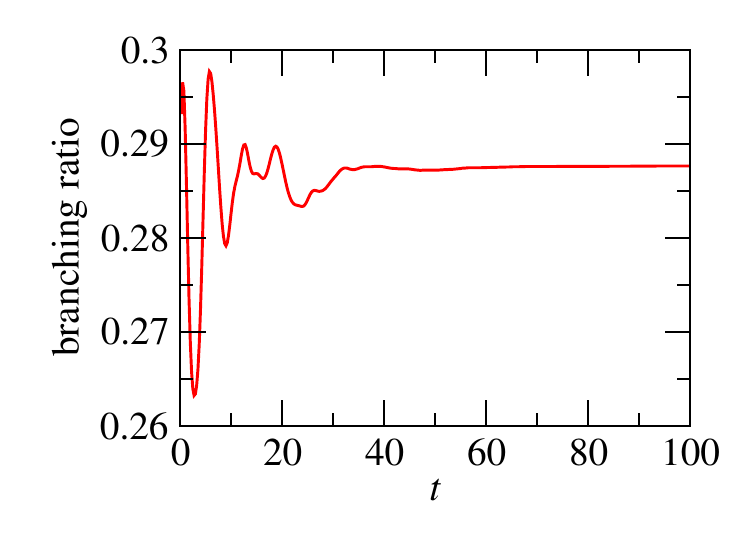} 
\caption{The ratio of the time-dependent transmission coefficients,  $\tilde{T}_1(t)/\tilde{T}_2(t)$, as a function of time, where $\tilde{T}_k(t)$ is defined 
by Eq. (\ref{eq:t-dep-tcoefficient}). 
}
\label{fig:t-dep-tcoefficient}
\end{center} 
\end{figure} 

Figure \ref{fig:t-dep-tcoefficient} shows the ratio of the transmission coefficients $\tilde{T}_1(t)/\tilde{T}_2(t)$ as a function of $t$, where the time-dependent 
transmission coefficients are defined as,
\begin{equation}
\tilde{T}_k(t)=\frac{2\pi}{\hbar}
    \gamma_{\rm in}\gamma_k
    \int^t_0dt'\,\sum_{i\in k}|\psi_i(t')|^2. 
    \label{eq:t-dep-tcoefficient}
\end{equation}
In the limit of $t\to\infty$, this provides the branching ratio in the time-dependent approach (see Eq. (\ref{eq:e-average})). 
As in the norm of the wave function, the ratio of the transmission coefficients first oscillates as a function of $t$ and then 
becomes a constant at large values of $t$. One can notice, however, that the convergence is quite rapid, much more rapid 
than the wave function norm itself shown in the lower panel of Fig. \ref{fig:survival}. That is, only a short time behavior contributes to the branching ratio. 
The converged value of the branching ratio is 0.288. 
Notice that $T_2$ is larger than $T_1$ since $\gamma_2$ is larger than $\gamma_1$, even though $P_2(t) < P_1(t)$ as is shown in 
Fig. \ref{fig:survival}. 

\begin{figure}[tb] 
\begin{center} 
\includegraphics[width=1.\columnwidth]{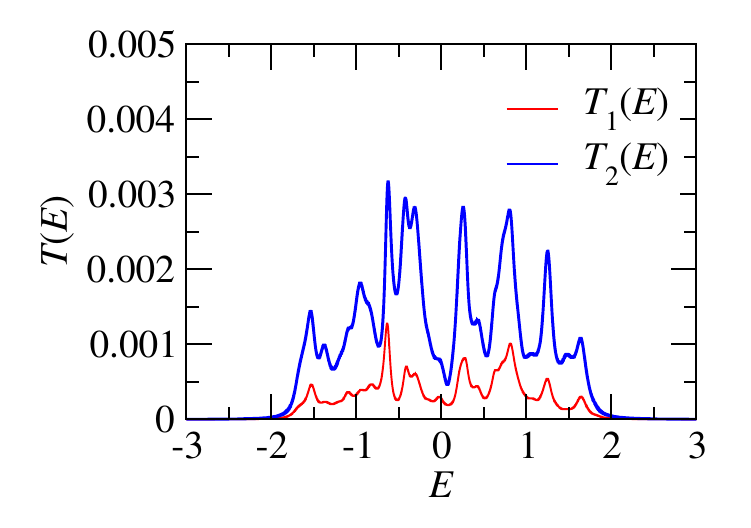} 
\caption{The transmission coefficients in the time-independent approach, Eq. (\ref{eq:datta2}), as a function of 
energy $E$. 
}
\label{fig:e-dep-T}
\end{center} 
\end{figure} 

Let us now compute the branching ratio using the time-independent approach and confirm the identity in Eq. (\ref{eq:e-average}). 
The transmission coefficients, Eq. (\ref{eq:datta2}), are plotted in Fig. \ref{fig:e-dep-T} as a function of energy $E$. 
They have a strong energy dependence, as each resonance peak tends to be isolated because 
the decay widths $\gamma_k$ are relatively small. 
By taking the ratio $\bar{T}_1/\bar{T}_2$, where the energy-averaged transmission coefficients are given by, 
\begin{equation}
    \bar{T}_k=\frac{1}{\Delta E}\,\int^\infty_{-\infty}dE\,T_k(E), 
\end{equation}
one finds that the ratio is 0.288 (in the actual calculation we evaluate the average by taking the energy 
integral from $E_{\rm min}=-3$ to $E_{\rm max}=3$ with 
the step of 0.01), in good agreement with the branching ratio in the time-dependent approach. 

\begin{figure}[tb] 
\begin{center} 
\includegraphics[width=1.0\columnwidth]{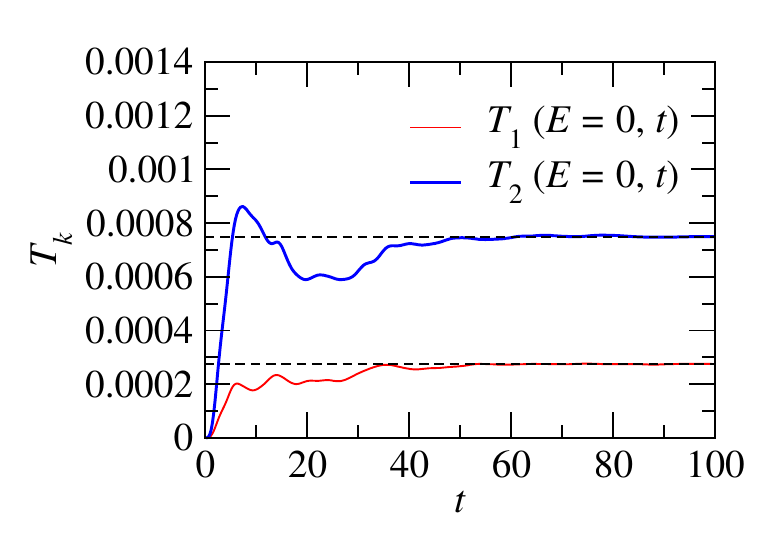} 
\caption{The transmission coefficients at $E=0$ evaluated with the time-dependent approach. 
The red thin solid line and the blue thick solid line denote the transmission coefficients evaluated with 
Eq. (\ref{eq:T-fixed}) for channel 1 and 2, respectively, while the dashed lines denote the results of the 
time-independent approach. 
}
\label{fig:T-fiexed}
\end{center} 
\end{figure}

Even though our main issue so far is the energy average of the transmission coefficients, the time-dependent approach also provides the transmission coefficients at a fixed value of $E$. 
That is, using Eq. (\ref{eq:green-time}), one can express 
the transmission coefficient given by Eq. (\ref{eq:datta2}) for a fixed value of $E$ as, 
\begin{equation}
   T_k(E)=\gamma_{\rm in}\sum_{i}\gamma_i^{(k)}\frac{1}{\hbar^2}\left|
    \int^\infty_0dt\,e^{iEt/\hbar}\psi_i(t)\right|^2.   
    \label{eq:T-at-E-td} 
\end{equation}
Fig. \ref{fig:T-fiexed} shows the transmission coefficients at $E=0$, evaluated with the time-dependent approach, that is, 
\begin{equation}
    T_k(E;t)=\gamma_{\rm in}\gamma_k\sum_{i\in k}\frac{1}{\hbar^2}\left|
    \int^t_0dt'\,e^{iEt'/\hbar}\langle i|e^{-i\hat{H}_{\rm eff}t'/\hbar}|1\rangle\right|^2,  
\label{eq:T-fixed}
\end{equation}
 as a function of $t$. 
The red thin solid line and the blue thick solid line denote the results for the channel 1 and 2, respectively. The dashed lines 
show the transmission coefficients in the time-independent approach. 
One can see that the transmission coefficients in the time-dependent approach coincide with those in the time-independent approach 
at large values of $t$. As in the branching ratio shown in Fig. \ref{fig:t-dep-tcoefficient}, the time-dependent transmission coefficients 
quickly converge to the asymptotic values, and thus the advantage of the time-dependent approach applies also to the 
transmission coefficients for a given value of $E$. 

\subsection{2GOE model}

\begin{figure}[tb] 
\begin{center} 
\includegraphics[width=1.05\columnwidth]{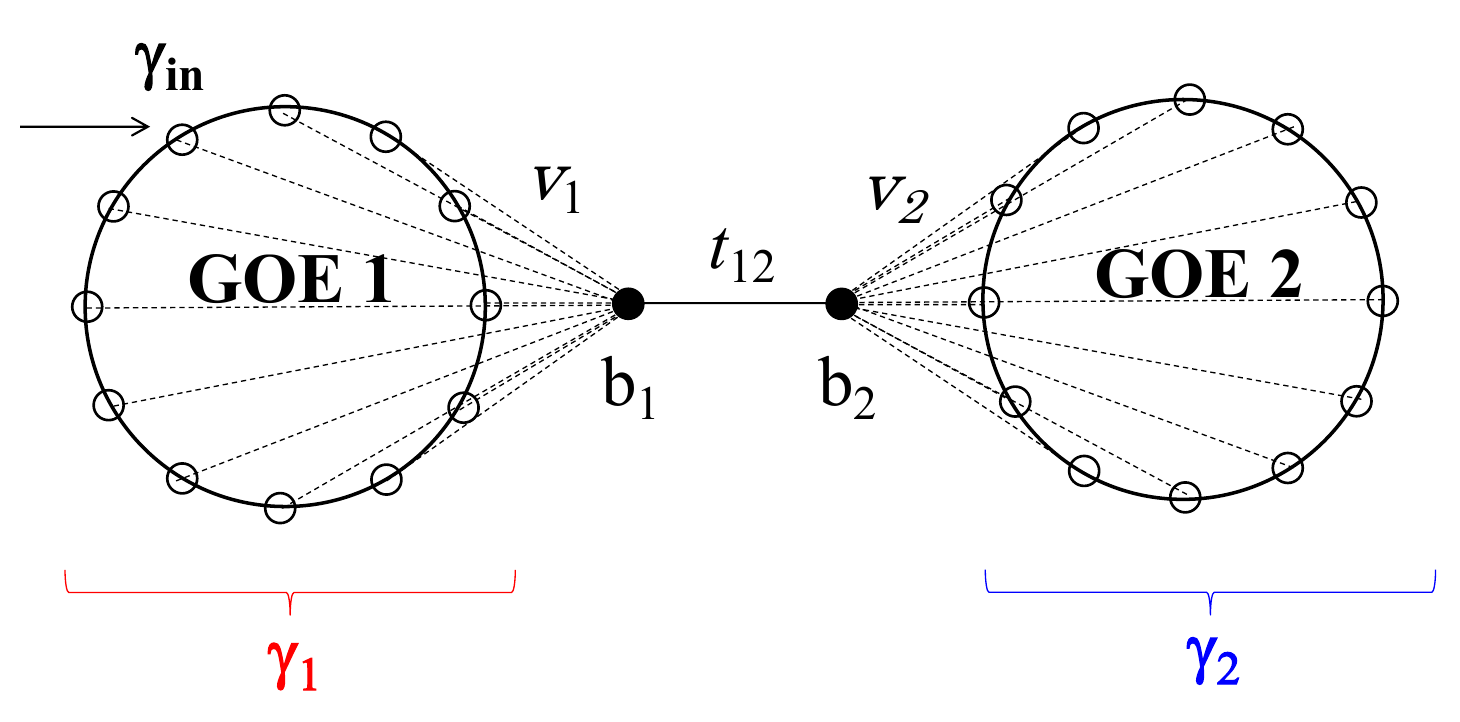} 
\caption{A schematic illustration of the model with 2 GOE matrices. 
Those 2 GOE matrices are coupled to two bridge states with random strengths. 
All the configurations in GOE1 (GOE2) have the decay width of $\gamma_1$ ($\gamma_2$), while the first configuration 
in GOE1 has an additional width $\gamma_{\rm in}$ due to the coupling to the reaction channel. 
}
\label{fig:model2}
\end{center} 
\end{figure} 

Let us next consider a model which consists of 2 GOE matrices connected via two bridge states (see Fig. \ref{fig:model2}). 
The model was employed in Ref. \cite{Bertsch2021} to discuss the transition state dynamics. 
In the model, the two GOE matrices have the dimension of $N_1$ and $N_2$, respectively, in which all the configurations in 
each of the GOE matrices have 
the decay widths $\gamma_1$ or $\gamma_2$ depending on whether the configuration belongs to GOE1 or GOE2. 
As in the previous subsection, we assume that one of the configurations in GOE1 is populated by a reaction, and this configuration has 
an additional width $\gamma_{\rm in}$ due to the coupling to the reaction channel. 
There are two bridge states, $b_1$ and $b_2$, between the GOE matrices. The left bridge state ($b_1$) couples to all the configurations in GOE1 with a random coupling constant, 
while the right bridge state ($b_2$) couples to all the configurations in GOE2. 
We assume that those coupling constants are random values, and 
denote the strength of the mean coupling constants as $v_1$ and $v_2$. 
The two bridge states are then coupled to each other with the strength $t_{12}$. 

With the parameters of $N_1=N_2=50$, $v_1=v_2=0.1$, and $t_{12}=-1$, together with the same values of the other parameters as those in 
the previous subsection, we obtain the branching ratio of 6.13 in the time-dependent approach. This can be compared with the branching ratio 
of 6.11 in the time-independent approach evaluated with 
$E_{\rm min}=-3$ and $E_{\rm max}$=3 in the energy integral.  
The slight difference is due to the finite values of $E_{\rm min}$ and $E_{\rm max}$ in the 
energy integration for the energy average: we have confirmed that the difference decreases as the energy range increases. 

\begin{figure}[tb] 
\begin{center} 
\includegraphics[width=1\columnwidth]{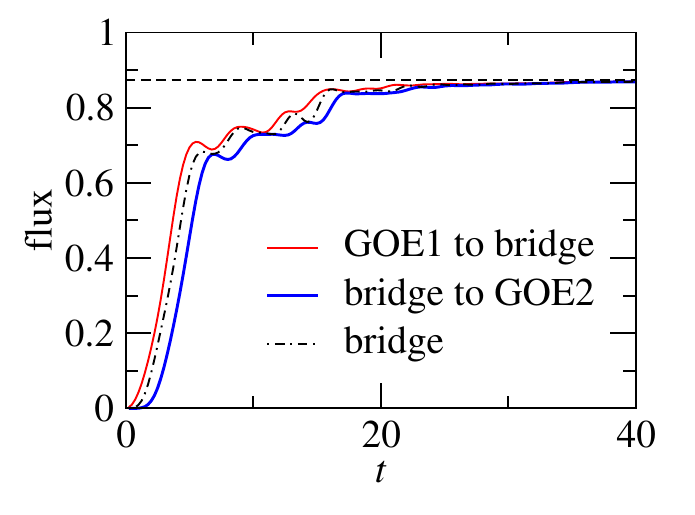} 
\caption{The time-integral of the fluxes. The thin red solid line denotes the total flux from the GOE1 matrix to the 
left bridge state, while the thick blue solid line denotes the total flux from the right bridge state to the GOE2 matrix. 
The black dot-dashed line shows the flux between the two bridge states. 
On the other hand, the fluxes obtained in the time-independent approach are plotted by the dashed line. 
}
\label{fig:flux}
\end{center} 
\end{figure} 

Figure \ref{fig:flux} demonstrates the validity of Eq. (\ref{eq:flux}) for the flux. 
The red thin solid line denotes the time-dependent flux from the configurations in GOE1 to the 
left bridge state, while the blue thick solid line denotes 
that from the right bridge state to the configurations in GOE2. 
These are given by, 
\begin{eqnarray}
\tilde{J}_{\rm GOE1\to bridge}(t)&=&\frac{2\pi}{\hbar}\int^t_0dt'\,\sum_{i\in 1}\tilde{J}_{i\to b_1}(t'), \\
\tilde{J}_{\rm bridge\to GOE2}(t)&=&\frac{2\pi}{\hbar}\int^t_0dt'\,\sum_{i\in 2}\tilde{J}_{b_2\to i}(t'), 
\end{eqnarray}
respectively. 
The dot-dashed line denotes the flux from the left bridge state to the right bridge state, 
\begin{equation}
\tilde{J}_{\rm bridge}(t)=\frac{2\pi}{\hbar}\int^t_0dt'\,\tilde{J}_{b_1\to b_2}(t').
\end{equation}
The dashed line shows the energy average of the corresponding fluxes, all of which are the same due to the flux conservation. 
One can see that the fluxes in the time-dependent approach coincide with each other at large time, and also the 
converged value agrees with the fluxes in the time-independent approach. This numerically confirms the 
validity of Eq. (\ref{eq:flux}) and at the same time the advantage of the time-dependent approach, as the 
convergence is relatively rapid as a function of $t$. 
Evidently, the time-dependent approach has an advantage for evaluating not only the transmission coefficients but also the fluxes. 

Incidentally, the rise of the fluxes at short times is in the order of the red thin solid line, the black dot-dashed line, and the blue thick solid line. 
This agrees with an intuitive picture of hopping from GOE1 to the bridge states, and then from the bridge states to GOE2. In this way, the time-dependent approach also provides an intuitive picture of the non-equilibrium dynamics. This is another advantage of using the time-dependent approach. 

\section{Discussion on numerical efficiency}

The studies presented in this paper
not only confirm the equality in Eq. (\ref{eq:e-average}) but also indicate that the time-dependent 
approach provides an efficient method to take an energy average of the transmission coefficients. 
That is, one would have to invert the Hamiltonian matrix for many values of $E$ in order to evaluate the energy average 
of the transmission coefficient. The cost of matrix inversion scales as $N^3$, where $N$ is the dimension of the matrix. 
This causes a huge numerical cost when $N$ is large, even though one may employ an efficient method for matrix inversion, 
such as the shift-invert Lanczos method \cite{uzawa2024-2}. On the other hand, 
the operation of the time-evolution operator, $e^{-i\hat{H}t/\hbar}$, 
onto a state vector costs only on the order of $N^2$, that is a much smaller cost than 
inverting the Hamiltonian matrix. Moreover, Figs. \ref{fig:t-dep-tcoefficient}, \ref{fig:T-fiexed}, 
and \ref{fig:flux} indicate that the time integration in Eq. (\ref{eq:e-average}) 
can be terminated at relatively short time, which further increases the efficiency of the time-dependent approach. 
Of course, if one diagonalizes the Hamiltonian matrix to obtain the eigenfunctions and the eigenvalues, one does not need 
to invert the Hamiltonian matrix at each $E$. However, the numerical cost for matrix diagonalization again scales as $N^3$, and moreover, it may not be numerically 
stable to diagonalize a complex matrix. All of these point to a numerical advantage of the time-dependent approach 
over the time-independent approach in evaluating the 
energy average of transmission coefficients. 

One can make a rough estimate of the convergence time. 
From the time-dependent Schr\"odinger equation, 
\begin{equation}
    i\hbar\frac{\partial}{\partial t}|\Psi(t)\rangle = \left(H-i\frac{\Gamma}{2}\right)|\Psi(t)\rangle, 
\end{equation}
one finds that the time derivative of the norm of the wave function, $P(t)=\langle \Psi(t)|\Psi(t)\rangle$ (see Eq. (\ref{eq:norm})), is given by,
\begin{equation}
    \frac{dP}{dt}=-\frac{1}{\hbar}\langle\Psi(t)|\Gamma|\Psi(t)\rangle\sim -\frac{1}{\hbar}Tr(\Gamma)\frac{1}{N}P(t). 
    \label{eq:dP/dt}
\end{equation}
In the last approximation, we have assumed that each component of the wave function $\psi_i(t)$ 
is randomly distributed for a complex quantum system, and on average 
$|\psi_i(t)|^2$ is equal to $P(t)/N$. 
Denoting $\bar{\Gamma}\equiv Tr(\Gamma)/N$, this equation leads to $P(t)\sim\exp(-\bar{\Gamma}t/\hbar)$. 
Using the same argument, one also obtains, 
\begin{equation}
    P_k(t)\sim\frac{N_k}{N}P(t)\sim\frac{N_k}{N}e^{-\bar{\Gamma} t/\hbar}. 
\end{equation}
Substituting this into the right-hand side of Eq. (\ref{eq:t-dep-tcoefficient}), 
one finally obtains, 
\begin{equation}
\tilde{T}_k(t)\sim\frac{2\pi\gamma_{\rm in}\gamma_k}{\bar{\Gamma}}
    \,
\frac{N_k}{N}\left(1-e^{-\bar{\Gamma} t/\hbar}\right). 
\end{equation}
If the convergence time $t_c$ is defined as the time at which $e^{-\bar{\Gamma} t_c/\hbar}=\epsilon$, 
it is given by $t_c=-\hbar\ln\epsilon/\bar{\Gamma}$. 
For the 1GOE model discussed in Sec. III A, the average decay width $\bar{\Gamma}$ is 0.15, leading to $t_c=46.1$ for $\epsilon=10^{-3}$. 
This value is consistent with the convergence time shown in Figs. \ref{fig:t-dep-tcoefficient} and \ref{fig:T-fiexed}. 

One can also make a rough comparison of the numerical efficiencies of the time-dependent and the time-independent 
approaches. To this end, we first notice that the level density for a GOE matrix is given by 
$\rho(E)=\rho_0\sqrt{1-(E/E_m)^2}$ with $\rho_0=\sqrt{N}/\pi v_{\rm GOE}$ and $E_m=2\sqrt{N}v_{\rm GOE}$ \cite{Bertsch2021}. 
The maximum energy, $E_m$, in the distribution determines the time step $\Delta t$ for time integrations in the time-dependent approach. 
If one takes $\Delta t\sim \sqrt{8}\hbar/E_m$ \cite{Marques2003,Giansiracusa2002}, the number of time steps required for convergence is given by, 
\begin{equation}
    N_{\rm time}\sim\frac{t_c}{\Delta t}\sim \frac{E_m}{\bar{\Gamma}}, 
\end{equation}
where we have assumed that $-\ln\epsilon/\sqrt{8}$ is of the order of unity. Notice that this is approximately the same as the number of energy steps $N_{\rm energy}$ 
required for the energy integrals in the time-independent approach, that is, $N_{\rm time}\sim N_{\rm energy}$. 
Therefore, for the energy average of transmission coefficients, the numerical cost for the time-dependent approach 
is approximately $N_{\rm time}N^2$, while that for the time-independent approach is 
$N_{\rm energy}N^3\sim N_{\rm time}N^3$. Therefore, the time-dependent approach provides a more efficient method 
compared to the time-independent approach when the dimension of a matrix, $N$, is large. 
For calculations at a fixed energy, the numerical cost for the time-dependent approach is of the order of 
$N_{\rm time}N^2$, while that for the time-independent approach is of the order of $N^3$. In this case, the 
time-dependent approach is more efficient than the time-independent approach provided that 
$N_{\rm time}$ is much smaller than $N$, $N_{\rm time}\ll N$. 

\section{Summary}

We have investigated the correspondence between the time-independent and the time-dependent approaches to the non-equilibrium 
Green function method. While the time-independent approach computes transmission coefficients for a fixed value of energy, the 
time-dependent approach deals with time-dependent transmission coefficients. We have first shown that 
Plancherel theorem, or Parseval theorem, allows one to relate 
the energy average of 
transmission coefficients in the time-independent approach with the time integral of the transmission coefficients 
in the time-dependent approach. 
A similar relation holds also for probability currents. 
Using schematic models with Gaussian Orthogonal Ensemble (GOE) of random matrices, we have numerically 
demonstrated these correspondences. We have found that the time integral could be terminated at a relatively 
early time to obtain the converged results. Since the manipulation of the time evolution operator onto a state vector is numerically 
much cheaper than the inversion of a matrix, this fact suggests a numerical advantage of the time-dependent approach over the time-independent 
approach, especially when the dimension of a Hamiltonian is large. 
Moreover, the time-dependent approach provides an intuitive view of the dynamics as hopping among sites at each time step. 

It would be an interesting future work to apply the time-dependent approach developed in this paper to realistic systems, such as 
nuclear fission, for which the dimension of a Hamiltonian matrix could be on the order of 10$^5$ \cite{Uzawa2025}. 
For nuclear fission, transmission coefficients oscillate rapidly as a function of energy, and it is sometimes useful to take an energy average to compare with experimental data, especially when 
the fine structure is not well resolved due to 
the experimental energy resolution.
In such a case, the time-dependent approach will provide a useful and effective means. 
We will report this in 
a separate publication. 

\section*{Acknowledgments}

We thank George F. Bertsch for his careful reading of the manuscript, many useful 
suggestions, and his encouragement.
This work was supported by JSPS KAKENHI Grant Numbers JP23K03414 and JP26K17162.

\appendix
\section{Absorption probability in the discrete basis formalism}

In this Appendix, we derive the trace formula, Eq. (\ref{eq:datta}), from the point of view 
of a scattering problem in three-dimension with a complex potential. 
For this purpose, let us consider $s$-wave 
scattering of a particle with mass $m$ with a spherical complex potential $V(r)-iW(r)$. 
The Schr\"odinger equation for the wave function 
$\Psi(r)\equiv \psi(r)/(\sqrt{4\pi}r)$ reads, 
\begin{equation}
\left(-\frac{\hbar^2}{2m}\frac{d^2}{dr^2}+V(r)-iW(r)\right)\psi(r)=E\psi(r),   
\label{eq:S-eq}
\end{equation}
where $E$ is the scattering energy. 
The boundary condition for $\psi(r)$ is given by 
\begin{equation}
    \psi(r)\to e^{-ikr}-Se^{ikr}~~~~(r\to \infty), 
\end{equation}
together with $\psi(r)=0$ at $r=0$. Here, $k$ is defined as $k=\sqrt{2mE/\hbar^2}$. 
The absorption probability is given by 
\begin{equation}
    T=1-|S|^2. 
\end{equation}
By combining the Schr\"odinger equation (\ref{eq:S-eq}) with its complex conjugate, 
one can derive another form of the absorption probability as \cite{Canto2013}, 
\begin{equation}
    T=\frac{2m}{k\hbar^2}\int^\infty_0dr\,W(r)|\psi(r)|^2. 
    \label{eq:T}
\end{equation}
If the coordinate is discretized with the mesh spacing of $\Delta r$, 
the three-point formula for the kinetic energy, 
\begin{equation}
    -\frac{\hbar^2}{2m}\frac{d^2}{dr^2}\psi(r)\sim t(\psi(r-\Delta r)-2\psi(r)
    +\psi(r+\Delta r)), 
\end{equation}
with $t=-\hbar^2/[2m(\Delta r)^2]$, 
leads to 
\begin{equation}
T=-\frac{1}{t\sin(k\Delta r)}\sum_iW(r_i)|\psi(r_i)|^2.   
\label{eq:T2}
\end{equation}
Notice that in the continuum limit, $\Delta r\to 0$, Eq. (\ref{eq:T2}) 
coincides with Eq. (\ref{eq:T}). 

Let us apply this to the Hamiltonian discussed in Sec. II. 
Writing the coupling constant between the site 1 and the scattering coordinate as $v$, 
the wave function $\vec{\psi}$ satisfies the Schr\"odinger equation, 
\begin{equation}
    \left(H-i\frac{\Gamma}{2}-E\right)\vec{\psi}=-(v\phi,0,0,\cdots,0)^T, 
\end{equation}
where $\phi$ is the scattering wave function at the site nearest to the system and $T$ denotes the transpose. 
Since the coupling with the reaction coordinate is explicitly considered here, the decay matrix $\Gamma$ 
should exclude $\Gamma_{\rm in}$. 
From this equation, one obtains the wave function $\vec{\psi}$ as, 
\begin{equation}
\psi_i=G(E)_{i1}v\phi. 
\label{eq:wavefunction}
\end{equation}
Substituting this into Eq. (\ref{eq:T2}), one obtains 
\begin{equation}
    T=-\frac{v^2|\phi|^2}{2t\sin(k\Delta r)}\sum_{i=1}^N\Gamma_{ii}|G(E)_{i1}|^2. 
\end{equation}
If one defines $\gamma_{\rm in}$ as, 
\begin{equation}
    \gamma_{\rm in}= -\frac{v^2|\phi|^2}{2t\sin(k\Delta r)}, 
\end{equation}
this is nothing but the trace formula, Eqs. (\ref{eq:datta}) and (\ref{eq:datta2}). 
When the decay matrix $\Gamma$ is decomposed as $\Gamma=\Gamma_1+\Gamma_2$, 
the transmission coefficient is also decomposed as 
$T=T_1+T_2$, with each of $T_k$ given by Eq. (\ref{eq:datta2}).

\bibliography{ref}

\end{document}